\documentclass{article}

\usepackage{arxiv}
\usepackage[hidelinks]{hyperref} 
\usepackage{booktabs} 
\usepackage{graphicx} 
\usepackage{cite} 
\usepackage{makecell}
\usepackage{multirow}
\usepackage{glossaries}
\usepackage{todonotes}
\usepackage{pgfplots}
\usepackage{pgfplotstable}
\usepackage{xspace}
\usepackage{amssymb}
\usepackage{xcolor}
\usepackage{colortbl}
\usepackage{algorithm2e}
\usepackage{arydshln}
\usepackage{minted}
\usepackage{paralist}
\newacronym{acm}{ACM}{Adaptative Multipart Cache}
\newacronym{lpc}{LPC}{Local Popularity Cache}
\newacronym{prec}{PreC}{Prefetch Cache}
\newacronym{orc}{ORC}{Other Regions Cache}

\newacronym{isp}{ISP}{Internet Service Provider}
\newacronym{rtt}{RTT}{Round Trip Time}
\newacronym{p2p}{P2P}{Peer-to-Peer}
\newacronym{dos}{DoS}{Denial of Service}
\newacronym{ddos}{DDoS}{Distributed Denial of Service}
\newacronym{PoP}{PoP}{Point Of Presence}
\newacronym{iot}{IoT}{Internet of Things}
\newacronym{ecc}{ECC}{Elliptic-Curve Cryptography}
\newacronym{cp-abe}{CP-ABE}{Ciphertext-Policy Attribute-Based Encryption}

\newacronym{bf}{BF}{Bloom Filter}

\newacronym{pec}{PEC}{Pervasive Edge Computing}
\newacronym{csprn}{CSPRN}{Cryptographically Secure Pseudo-Random Number}
\newacronym{aws}{AWS}{Amazon Web Services}
\newacronym{sso}{SSO}{Single Sign-On}
\newacronym{idp}{IdP}{Identity Provider}
\newacronym{aia}{AIA}{Attribute-Issuing Authority}
\newacronym{dht}{DHT}{Distributed Hash Table}
\newacronym{jwt}{JWT}{JSON Web Token}

\newacronym{accm}{ACCM}{Access Control Contents Message}
\newacronym{iv}{IV}{Initialization Vector}

\newacronym{nsi}{NSI}{Namespace Instance}
\newacronym{aes}{AES}{Advanced Encryption Standard}
\newacronym{rsa}{RSA}{Rivest-Shamir-Adleman}
\newcommand{\sys}{\textsl{Cloth}\xspace}

\newcommand{\thyme}{\textsl{Thyme}\xspace}

\newcommand{\ms}{\textsl{Metadata Service}\xspace}
\newcommand{\aus}{\textsl{Authentication Service}\xspace}
\newcommand{\aas}{\textsl{Access Control Service}\xspace}
\newcommand{\nsi}{\textsl{Namespace Repository}\xspace}

\pgfplotsset{compat=1.18}

\title{\sys: Secure and Private Device-to-Device Data Sharing at the Edge}

\date{}

\usepackage{authblk}

\newbox{\orcid}\sbox{\orcid}{\includegraphics[scale=0.06]{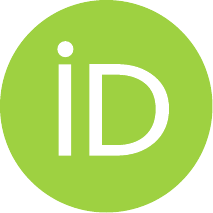}} 
\author[1,2]{Hugo Lopes}%
\author[1]{%
Hervé Paulino \href{https://orcid.org/0000-0000-0000-0000}{\usebox{\orcid}\hspace{1mm}}}

\affil[1]{NOVA LINCS, 
NOVA School of Science and Technology (NOVA FCT), NOVA University Lisbon, Portugal\thanks{This work is supported by NOVA LINCS (UID/04516/2025) with the financial support of FCT.IP:  \url{https://doi.org/10.54499/UID/04516/2025}} \linebreak
    \textbf{email}: herve.paulino@fct.unl.pt}
    
\affil[2]{At the time of his contribution to this work.}

\begin{document}

\maketitle


\begin{abstract}
The growing adoption of mobile and edge devices has increased the need for secure and efficient data-sharing mechanisms that do not rely on centralized cloud infrastructures. In this paper, we present Cloth, a system that provides access control and data privacy for device-to-device data sharing at the edge.
Cloth employs a hierarchical namespace model to organize shared data and enforce fine-grained access control. Data confidentiality is ensured through symmetric encryption, with keys managed according to users’ permissions. To support dynamic membership, Cloth incorporates key-rotation mechanisms
By combining lightweight authorization and cryptographic protection, Cloth preserves the decentralized nature of edge environments while ensuring secure data sharing in scenarios characterized by low latency, intermittent connectivity, and limited trust assumptions.
\end{abstract}







\section{Introduction}

The growing proliferation of mobile devices, \gls{iot} equipment, and edge infrastructures has intensified the demand for efficient mechanisms to share, store, and process data closer to end users. At the same time, applications are increasingly generating data that is local in scope, short-lived, and consumed by geographically nearby users. While cloud computing has been highly successful in providing virtually unlimited storage and computational resources, relying exclusively on distant data centers often incurs unnecessary latency, increased bandwidth consumption, and reduced resilience to connectivity disruptions.
Edge computing addresses these limitations by moving computation and storage closer to where data is produced and consumed~\cite{shi2016edge, satyanarayanan2017emergence}. 

Despite its benefits, the edge paradigm introduces important security and privacy challenges. Unlike traditional cloud infrastructures, edge environments are inherently decentralized and often rely on heterogeneous devices and administrative domains. As highlighted by Roman \textit{et al.}~\cite{ROMAN2018680}, the geographical distribution of edge resources creates a unique security landscape: while attacks may be confined to a smaller geographical area, compromising an edge node can affect all users and services operating within that region. Furthermore, edge systems frequently rely on devices that are not fully trusted, increasing the risk of data exposure and unauthorized access.

These concerns are particularly relevant in applications involving personal or sensitive information. Data generated by mobile and IoT devices may reveal users' habits, locations, social relationships, or other private details. Consequently, ensuring that only authorized users can access shared data becomes a fundamental requirement. Simultaneously, the decentralized nature of edge environments must be preserved to avoid  excessive reliance on centralized infrastructures.

Traditional access control mechanisms are often ill-suited to this setting. Many existing solutions assume permanent connectivity to trusted cloud services or require storage providers to participate in the trusted computing base. Such assumptions are difficult to satisfy in highly dynamic edge environments, where connectivity may be intermittent and storage services may be operated by untrusted parties. Moreover, supporting user revocation efficiently remains a significant challenge, particularly when data is replicated across multiple devices.

This paper focuses on the problems of access control, and data confidentiality in edge-based data-sharing systems. Our goal is to ensure that sensitive information remains protected even when storage services and communication infrastructures cannot be fully trusted. We target collaborative and social applications in which preserving users' privacy is often more critical than guaranteeing uninterrupted service availability.

To this end, we present \sys, a system that provides access control and data privacy for device-to-device (D2D) data sharing at the edge. Cloth adopts a user-centric model in which permissions are associated with users rather than devices. It combines authenticated identities, namespace-based access control, and cryptographic protection to ensure that only authorized users can access shared data. The system supports dynamic permission management, including user revocation through key rotation mechanisms. Furthermore, Cloth is designed to operate over decentralized storage substrates and does not require storage services to be trusted with plaintext data or encryption keys.

To demonstrate the feasibility of our approach, we integrated Cloth  with the Thyme~\cite{DBLP:journals/fgcs/SilvaCPLLP21} data-sharing platform, showing how access control, and privacy-preserving data sharing can be achieved in a practical edge computing environment without sacrificing decentralization.

\section{Related Work}
\label{sec:related}

Security and privacy in edge computing and D2D data sharing have been extensively surveyed in the literature~\cite{ROMAN2018680, edgeCompSec_SA+challenges, DataSec&PrivPres, fullReview}. The works that relate more closely to Cloth are the ones that target data confidentiality and access control for private edge data sharing.


To reduce computational overhead on mobile devices, Cloak~\cite{cloak} adopts a stream-cipher approach in which computationally expensive key generation is delegated to a cloud service, leaving only lightweight XOR operations to end devices. While effective from a performance perspective, Cloak introduces cloud-bound RTTs to obtain pseudo-random streams, which can negatively affect user experience in D2D environments with intermittent connectivity. In contrast, Cloth uses cloud-backed identities only for authentication and credential management, while access verification and data operations remain entirely local to the edge.


Advanced cryptographic mechanisms are often employed to achieve confidentiality without trusting intermediate infrastructure. While fully homomorphic encryption remains impractical for mobile devices
, Ciphertext-Policy Attribute-Based Encryption (CP-ABE) enables fine-grained access control through embedded access policies.
APECS~\cite{acm_APECS} extends this approach with multiple attribute authorities, reducing dependence on a single authentication provider but still requiring  interactions with cloud-hosted authorities. SEAF~\cite{securedEdgeSystem} combines linear encryption, bilinear maps, and hash chains to support privacy preservation and revocation, but relies on rigid, level-based authorization structures.
Zheng et al.~\cite{Zheng2025} proposed a hierarchical access control framework for cloud-edge-end environments using attribute revocation and smart contracts. However, as with many CP-ABE-based schemes, pairing operations and cryptographic management is computationally demanding for resource-constrained edge devices.


Several edge-oriented systems attempt to balance security and efficiency. TACTIC~\cite{tactic} provides distributed access control in Information-Centric Networking using public-key infrastructures, routing tags, and Bloom filters. However, mobile users must frequently obtain new tags as they move across network regions. Lightweight ECC~\cite{lightECC} reduces device-side cryptographic costs through midway re-encryption, but requires intermediate edge nodes to access plaintext data, thereby breaking end-to-end privacy and making the approach unsuitable for direct D2D communication.

Yu et al.~\cite{Yu2023} combine lightweight symmetric encryption with localized data isolation to support efficient data sharing in edge-enabled IoT systems. Although computationally efficient, the proposed authorization model is largely static and lacks support for dynamic, hierarchical permission management.

\paragraph{Discussion}

Existing solutions generally fail to simultaneously provide low-latency edge operation, end-to-end data privacy, and flexible access control. Centralized identity services offer robust authentication but introduce cloud dependencies. Edge-oriented alternatives either trust intermediate entities~\cite{lightECC}, rely on computationally expensive cryptographic primitives~\cite{Zheng2025}, or employ static authorization models~\cite{Yu2023}.

Cloth adopts a hybrid approach that separates authentication from data access. Authentication is delegated to a centralized service only for credential issuance and updates, while data sharing and access verification take place locally at the edge. Access control is enforced through namespace-specific encryption keys embedded in authenticated user tokens, ensuring that neither storage services nor edge infrastructure have access to plaintext data. In addition, Cloth supports hierarchical namespaces, dynamic permission management, and efficient user revocation through key rotation, while preserving the low-latency characteristics required by edge applications.


\section{System Model and Architecture}
\label{sec:models}

We consider a network, typically wireless, consisting of potentially mobile devices and at least one edge server, which together define a \textit{region}. Edge servers are assumed to have Internet connectivity and can therefore communicate with cloud services. Devices are not subject to mobility constraints and may join or leave the region at any time, either permanently or temporarily.
Furthermore, they support asynchronous communication, either indirectly through the region's access infrastructure or directly using device-to-device communication technologies such as Bluetooth, Wi-Fi Aware, or Zigbee.
Device Internet connectivity is optional.

\subsection{Metadata and Storage Services}

The region hosts a storage system encompassing both data and metadata services. 
The storage substrata may be centralized at the edge or supported by the devices themselves by means of a \gls{dht} or  equivalent.

Data within the storage system is organized into namespaces, with each namespace serving as a realm of identifiers, creating a distinct scope for the indexing keys (or tags, to avoid name clashes with encryption keys). 
 Moreover, namespaces are organized hierarchically, allowing a single namespace to encompass multiple subordinate namespaces. 
 For instance, consider a top-level namespace named ``\textit{Some University}'', housing information pertinent to the Some University. Within this overarching namespace, a sub-namespace such as ``\textit{Computer Science Department}'' may be established to exclusively manage data relevant such  department.
 
Each namespace is identified by a unique identifier, known as the \textit{namespace ID}. To read or write contents from a  namespace, users must provide the corresponding namespace ID.
We assume that the storage service offers an API with operations
for creating and deleting namespaces, as well as for inserting, reading, and deleting data within a namespace, referred to as \textit{put}, 
\textit{get},
and \textit{delete}, respectively.
To insert data, a tag must be provided along with the corresponding data to be stored in the system.
 The tag serves as a unique identifier for the data, allowing for later retrieval, updates and removal. 
 %

\subsection{Public and Private Namespaces}

We distinguish between two types of namespaces: \textit{public} and \textit{private}. Both operate in a similar manner, with the distinction lying in the privacy guarantees they offer. Public namespaces provide no privacy guarantees whatsoever. On the other hand, in private namespaces, access is controlled, and the contents are encrypted. 
Access control enforcement operates at the namespace level, meaning that a user either has access to all contents within the namespace or none at all. As the name suggests, public namespaces are open to all users, and therefore, no access control measures are enforced.

When it comes to hierarchical namespaces, for public namespaces, the hierarchy primarily serves as a means of organizing contents, as the accesses are not segregated. Conversely, in the realm of private namespaces, the hierarchy is also used to structure access permissions. Essentially, a user with access to a sub-namespace
will inherently have access to all its parent namespaces. Conversely, a user with access 
to a given namespace
cannot publish or view the contents in  
any of its sub-namespaces.


\subsubsection{Permissions Levels}
In both private and public namespaces, users with access can be assigned three distinct levels of interaction permissions, namely:
\begin{inparadesc}
    \item [] \textbf{Read Only} -- users can solely subscribe to and download published contents.
    \item [] \textbf{Read-Write} --  users may subscribe to and also to publish contents.
    \item [] \textbf{Read-Write-Admin} -- extends the latter  permissions  with the capability to manage the namespace, which includes overseeing user permissions and creating new sub-namespaces.
\end{inparadesc}

In public namespaces, all users who join the namespace are assigned the same level of permissions. This permission level is determined by the user who creates the namespace. 
Private namespaces offer greater flexibility to their administrators, allowing for more nuanced control over permissions. The administrator has the ability to specify the permission level for each user individually when granting access to the namespace.


\subsubsection{The Namespace Repository}
\label{sec:indexNamespace}

The management, access and oversight of namespaces requires the existence of a repository that maintains their current state.
In \sys this repository is known as the \nsi, which
 operates like a map.
 The key (tag) in this map is an internally generated identifier 
and the value includes the namespace's name, ID, and potentially 
other deployment-specific information.
Regardless of whether a namespace is public or private, the information stored  is the same, but 
the nature of the mapping tag differs.

For public namespaces, the \nsi's role is to store information about the currently active namespaces in a specific region.
The namespace's tag  is, hence, the namespace's name.

The data published in private namespaces is encrypted. As detailed later, the encryption key may change during the namespace's lifetime. Consequently, in private namespaces, the \nsi is responsible for tracking the current encryption key version. For read access, namespace entries are indexed by the version of the current encryption key; for write access, this version is combined with the write tag ($wtag$) assigned to users with write permissions. Whenever the encryption key changes, its version changes as well, requiring the corresponding \nsi entries to be updated, even though the namespace information itself remains unchanged.

\subsection{The \aus and the \aas}
Prioritizing access control and data privacy, authentication is outsourced to a third-party \aus that needs to be accessible to all user devices. We anticipate that the most common deployment will be one where the \aus takes the form of a cloud service. Other options are, however, possible, with the \aus running on a edge server, on a mobile device, or distributed across multiple devices, particularly in hyper-local or Internet-constrained environments, as long as the service remains accessible to every user in the region.

Access control is managed by \sys's \aas, which operates within the region, typically on one of the edge servers.
The \aas must be able to interact with the \aus whenever necessary.

%


\section{Security Assumptions}

\sys adopts a \textit{user-centric} approach, where permissions are assigned to users rather than devices. Consequently, users must be identifiable, with authentication providing the means to validate their identity.
Upon successful authentication, the \aus issues an \textit{ID Token} containing, at a minimum, the user's unique identifier and a set of tuples of the form $\langle ns\_name, key, wtag \rangle$, where $ns\_name$ identifies a private namespace accessible to the user, $key$ is the namespace encryption key, and $wtag$ grants write permissions. As the primary mechanism for enforcing access control, the ID Token must be verifiable to prevent tampering.

We assume that the \aus and the \aas are trusted entities, whereas the \ms, 
the \nsi, and the network are untrusted and susceptible to eavesdropping. Therefore, all communications involving sensitive information, particularly between users' devices and the \aus, must be protected through encrypted channels.

Following Kerckhoffs' principle, we assume that an attacker has complete knowledge of the system design and security mechanisms, with security relying solely on the secrecy of cryptographic keys. Although Byzantine behavior is not considered, we assume the presence of malicious users who may attempt to: (i) gain access to unauthorized or revoked namespaces; (ii) read intercepted messages; (iii) write to namespaces with only read permissions; or (iv) continue writing after their permissions have been revoked.

Accordingly, we assume that even if the network infrastructure is compromised, the confidentiality and integrity of namespaces are preserved as long as ID Tokens and encryption keys remain protected on authorized devices.


\section{\sys}
\label{cha:secSys}

In this section, we describe the mechanisms through which \sys enforces access control and data privacy.



\subsection{Creating and Accessing  Namespaces}
Creating a namespace follows a two-step process triggered by a device. 
First, the ID Token of the namespace's administrator must be modified to include the ID of the new namespace and its encryption key. This is achieved by contacting the \aas, which in turn communicates with the \aus to verify if the user's ID Token includes permission to create the namespace (in case the namespace is a subspace of another).
Upon the success of the first step, 
the \nsi is updated to include the new entry. 
For this purpose, the device computes the encryption key version, serving as the namespace's tag, and stores the namespace's information in the repository.


To enter any namespace, be it public or private, users must possess the corresponding namespace ID. 
In what concerns public namespaces, \sys provides access to the tags of all entries in the \nsi, for all devices. In turn, for private namespaces, the tag used to query the \nsi must be computed from the encryption key retrieved from the user's ID token. 
With the  tag in hand, the device can retrieve the namespace information, including the namespace ID, from the \nsi and gain entry to the namespace.



\subsection{Access Control}
\label{sec:accCont}

In private namespaces, content should be accessible only to authorized users. Users without the appropriate permissions must not be able to read content, publish new data, or create sub-namespaces. Access control is enforced through namespace encryption keys: users can access a namespace only if they possess its current encryption key. Since each namespace is associated with a single key, controlling access to that key is sufficient to control access to the namespace.


Accordingly, to \textit{grant access} to a user, the namespace administrator relies on the \aas, deployed in the region and connected to the \aus. The administrator sends an encrypted message containing its ID Token and the namespace encryption key. The message is protected using a symmetric one-time key generated by the \aas and securely distributed to the user's device using asymmetric encryption. Section~\ref{sec:encryption} details a concrete implementation of this key exchange procedure.

Upon receiving the request, the \aas validates the administrator's ID Token and verifies that the requester is indeed the namespace administrator. If the verification succeeds, the \aas requests the \aus to update the target user's ID Token with the corresponding namespace entry, granting access to the encryption key and, consequently, to the namespace contents.

\textit{Revoking access} 
\label{subsec:revokeAccess}
ensures that the target user cannot access newly published data, but it does not prevent access to data that was published while the user's permissions were still valid.

The procedure
begins by removing the namespace entry from the user's ID Token. However, this measure alone is insufficient, as a malicious user may have previously stored the encryption key. To prevent continued access, the namespace encryption key is also changed.
To that end, the administrator sends a request to the \aas containing its ID Token, the identifier of the user to be removed, and a newly generated encryption key. As with access grants, the request is encrypted and all credentials are verified. Once validated, the \aas instructs the \aus to remove the namespace entry from the revoked user's token.

The \aas then updates the ID Tokens of all remaining authorized users with the new encryption key. Simultaneously, the \nsi is updated by replacing the current namespace entry with one tagged with the version of the new key. Finally, all users with write access to the namespace in the region are notified so they can immediately switch to the updated key.


\subsection{Accessing Data in a Private Namespace}
\label{sec:accessPrivNs}

\subsubsection*{Read Access}
\label{subsec:readAccessPrivNs}

Reading data from a private namespace requires possession of the namespace's current encryption key, which is used to decrypt the stored content.
A decryption failure indicates that the data was encrypted with an unknown key. This may occur because the namespace key has been updated or because an invalid key is being used (case that will be addressed in Section~\ref{sec:secEval}).

\begin{figure}[t]
  \centering{
\includegraphics[width=\linewidth,trim=0 6.5cm 0 0, clip]{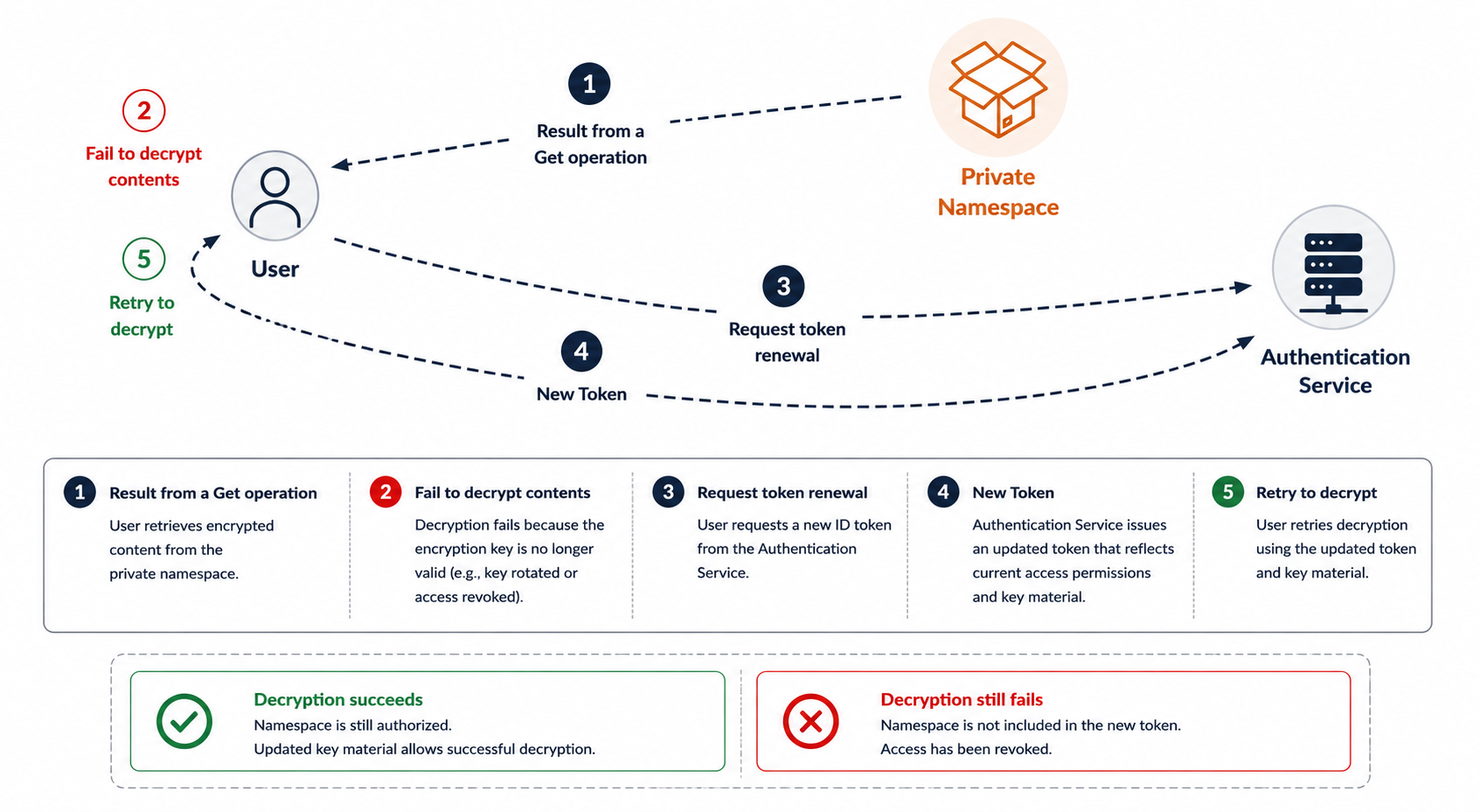}}
  \vspace{-10pt}
  \caption[Logged In Getter with no Access]{
  Attempt to access a private namespace by a logged-in user when in the presence of revoked permissions. 
  }
  \label{fig:accContLoggedGet}
  \vspace{-5pt}
\end{figure}

Since key updates are triggered by access revocation, two scenarios are possible: either the user has lost access to the namespace or another user has been removed. To distinguish between them, \sys requests a refreshed ID Token from the \aus. If the updated token still contains the namespace entry, the user retains access and simply replaces the local encryption key with the new one. Otherwise, the access has been revoked.
If decryption continues to fail after updating the key, the user contacts the source device. This serves both to verify the validity of the content and to allow the source device to refresh its own key if it missed a previous notification and reencrypt the data with the new key.
 The process is illustrated in Figure~\ref{fig:accContLoggedGet}.

This reactive approach updates encryption keys only when decryption fails, avoiding the need to notify every read-only user whenever a key rotation occurs.
Users who are offline during a key update automatically receive the latest keys upon their next login, when their ID Token is refreshed.
To reduce the reencryption requests, each device may cache previously used encryption keys for known namespaces and try them upon a decryption failure before issuing the request.

\subsubsection*{Write Access}
\label{subsec:writeAccessPrivNs}

Publishing content in a private namespace requires the namespace identifier, the current encryption key, and a write access tag ($wtag$).

The main challenge is preventing users with read-only permissions, or whose access has been revoked, from writing to a given namespace. Although both may know the namespace ID, only authorized writers possess the valid $wtag$, while only authorized users possess the current encryption key. Nevertheless, a malicious user may attempt to bypass client-side validation and directly interact with the storage service.

\begin{figure}[t]
  \centering{
    \includegraphics[width=\linewidth,trim=0 2.5cm 0 0, clip]{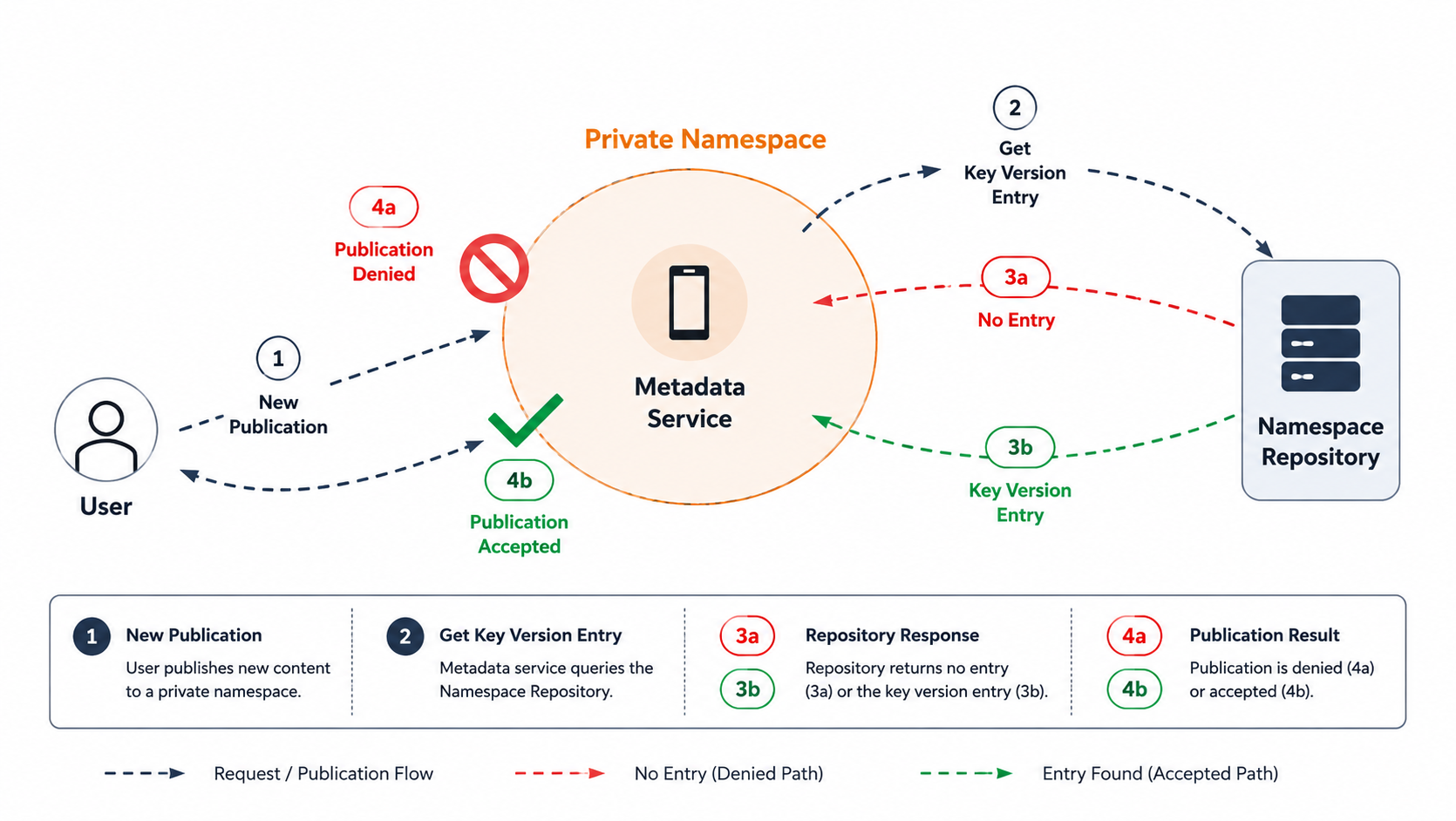}}
    \vspace{-20pt}
  \caption[Logged in Publisher with no Access]{Logged In user with revoked access trying to publish new contents}
  \label{fig:accContLoggedPut}
  \vspace{-5pt}
\end{figure}

To address this issue, validation is delegated to the \ms. However, since the \ms is not part of the trusted computing base, it does not possess namespace encryption keys and cannot verify publications by decrypting their contents.
Instead, \sys augments write operation metadata with the version of the encryption key used and the corresponding write tag. A \textit{put} operation therefore includes metadata of the form:
$\langle id, user\_id, addr, tags, ns\_id, key\_version, wtag \rangle$
where $id$ uniquely identifies the object, $user\_id$ identifies the writer, $addr$ is the address of the device performing the operation, $tags$ is the set of associated tags, $ns\_id$ identifies the namespace, $key\_version$ denotes the encryption key version and $wtag$ grants write permissions.

The tag used to query the \nsi is obtained by concatenating $wtag$ and $key\_version$. The \ms simply verifies whether the \nsi contains an entry matching this tag. If such an entry exists, the publication is accepted and its metadata stored; otherwise, the operation is rejected and discarded (see
Fig.~\ref{fig:accContLoggedPut}).


\subsection{Privacy}
\label{sec:conf}
Since encryption is performed primarily on mobile devices, both computational overhead and energy consumption were key factors in the design of \sys. The selected encryption mechanism must provide adequate security while remaining efficient enough for resource-constrained devices operating at the edge.
Another important consideration is the limited size of the ID Token. Users obtain the encryption keys for the private namespaces they can access through the token issued after authentication. Because these tokens are intentionally compact, storing large amounts of key material would either increase token size or reduce the number of namespaces that can be represented within a single token. Although access information could be stored in external secure repositories, \sys was designed to minimize external dependencies and make conservative use of the available token space.

To address these constraints, we considered two alternative  approaches. The first relies on AES, a widely adopted symmetric encryption algorithm that offers strong security guarantees and has withstood extensive cryptographic scrutiny. 

The second approach adopts a lightweight stream-cipher design inspired by Cloak. Rather than relying on computationally intensive cryptographic operations for every publication, it uses a pseudo-random key stream and simple XOR operations to encrypt and decrypt data. This substantially reduces processing overhead and energy consumption, making it attractive for scenarios where performance and battery lifetime are primary concerns.
However, this gain in efficiency comes at the cost of weaker security guarantees. As with stream ciphers in general, security depends heavily on the quality and unpredictability of the generated keystream. Furthermore, because published content may vary significantly in size, the same pseudo-random stream may need to be reused or extended, increasing exposure to cryptanalytic attacks. As noted by Stallings \textit{et al.}~\cite{Stallings2011}, stream ciphers require cryptographically strong, long-period keystreams, and reusing the same keystream across different messages is inherently insecure. In particular, XORing ciphertexts encrypted with the same keystream reveals relationships between the corresponding plaintexts, potentially leaking information to an attacker.

Consequently, the two approaches represent different points in the security--performance spectrum. AES incurs a higher computational cost but provides significantly stronger security guarantees. In contrast, the stream-cipher approach improves performance and energy efficiency while offering a lower level of cryptographic protection. The choice between the two ultimately depends on the requirements of the target deployment and the balance sought between security, performance, and device autonomy.

\section{Implementation}
\label{cha:implementation}

This section presents a concrete implementation of \sys within the EdgeGarden ecosystem for data sharing, storage, and computing at the mobile edge. We first introduce the relevant components of EdgeGarden and then describe how \sys is integrated into the system, providing concrete realizations of the \aus, the \nsi, the \aas, and the \ms.

\subsection*{The EdgeGarden Ecosystem}

EdgeGarden provides a set of solutions for data sharing~\cite{DBLP:journals/fgcs/SilvaCPLLP21,DBLP:conf/mobiquitous/DiasSP21,DBLP:journals/fgcs/BarretoPSP23,DBLP:conf/nca/SaramagoSPL25,DBLP:conf/sac/PachecoVP25}
and computing~\cite{DBLP:conf/europar/SanchesSTP20,DBLP:conf/mobiquitous/CoelhoRP22} at the mobile edge. These solutions enable devices to share data without relying on centralized services, while leveraging edge servers whenever available. From this ecosystem, we use \thyme~\cite{DBLP:journals/fgcs/SilvaCPLLP21} and GardenBed~\cite{DBLP:conf/wowmom/SilvaVP20}.

\thyme is a data sharing and storage system for mobile edge environments that combines device and edge resources, while optionally leveraging cloud storage when required. It integrates a storage interface with a topic-based Publish-Subscribe abstraction, following a data-centric design built on a group-based \gls{dht}. Groups act as virtual Publish-Subscribe brokers, responsible for matching subscriptions with published content and storing both subscriptions and metadata (which corresponds to the \ms used by \sys). The actual data remains stored at the source node and may be replicated over time via explicit downloads or proactive replication. Communication with a group is handled by a randomly selected member, which executes operations on behalf of the group, including group-wide actions.

\subsection*{Architecture}

\begin{figure}[t]
\includegraphics[width=\linewidth]{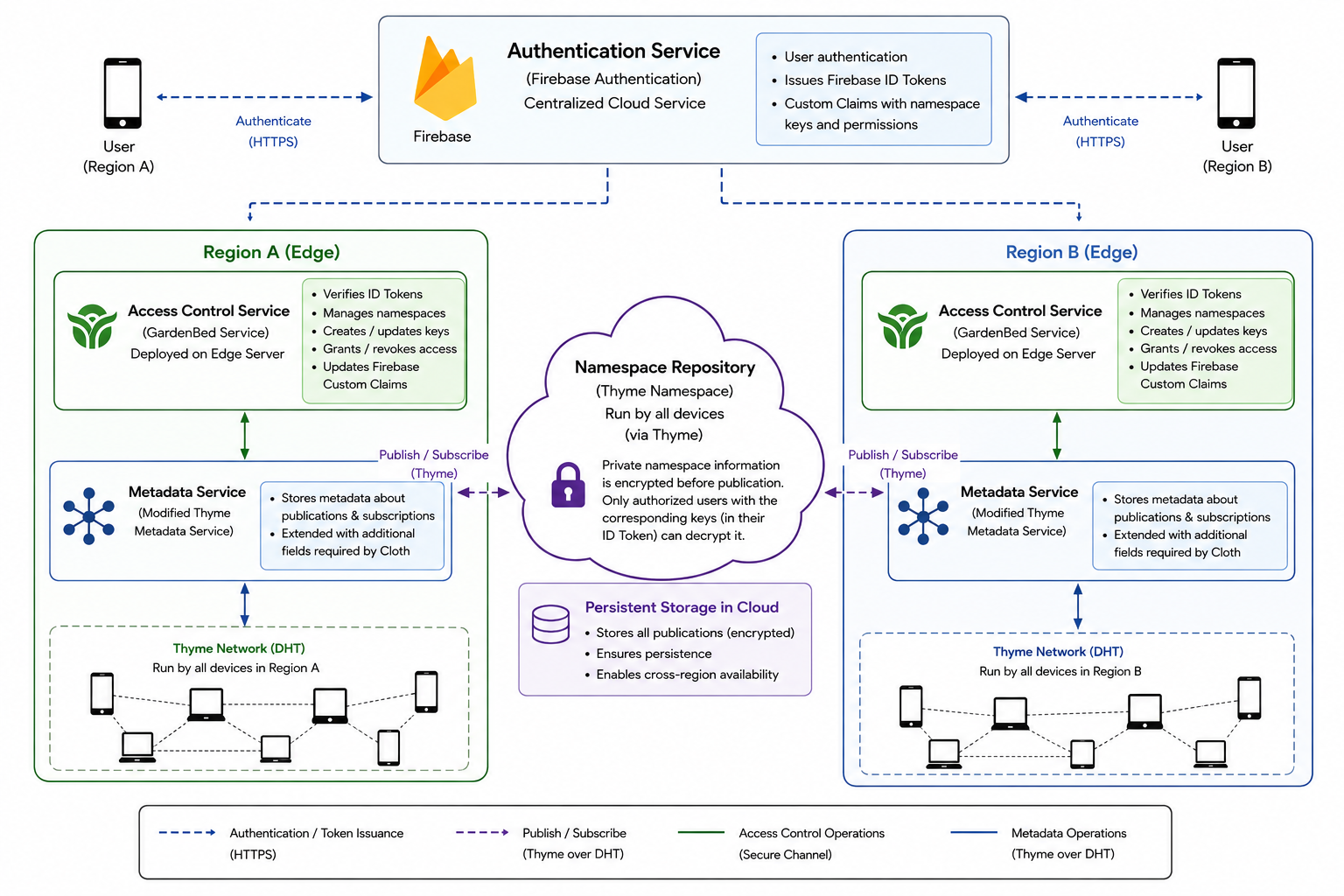}
\vspace{-10pt}
\caption{Integration of \sys in EdgeGarden}
\label{fig:arch}
\vspace{-10pt}
\end{figure}

Figure~\ref{fig:arch} illustrates the architecture of the proposed solution. The \aus is implemented as a centralized cloud service using Google Firebase Authentication (\url{https://firebase.google.com/}).
The \aas runs as a GardenBed service deployed on an edge server within the region. The \nsi is implemented as a \thyme namespace known to all users. 
To ensure persistence, publications to the \nsi may be stored in the cloud, while edge servers cache this information locally to support regional access and cross-region availability. This enables accessing a namespace created in one location from another region.
The \ms is a extension of \thyme's, including the additional fields required by \sys.

\subsection*{\aus}
\label{sec:firebase}

Users authenticate using email-password credentials or Google accounts via Firebase Authentication. Firebase issues signed \gls{jwt} ID Tokens that can be securely verified and include up to 1000 bytes of custom claims. In \sys, these claims store access control information, including namespace identifiers, encryption keys, and write permissions.
 After authentication, the ID Token is retrieved by the device and used to access the namespaces the user is authorized for. 
%
To validate and update tokens, the \aas uses the Firebase Admin SDK, which supports both verification and modification of custom claims over secure HTTPS connections.


\subsection*{\nsi}
\label{sec:accContImplementation}

The \nsi is populated through publications associated with namespace tags. Public namespaces use their name as the tag and are grouped under a dedicated \textit{Public} sub-namespace to simplify lookup.
For private namespaces, the tag corresponds to the version of the encryption key, derived by hashing the key using SHA-256 (concatenated with the \textit{wtag} for write accesses). This ensures unpredictability while avoiding exposure of the actual key. The hash is used solely for indexing and does not provide additional cryptographic protection.





\subsection*{Interaction with the \aas}
\label{sec:encryption}

Communication with the \aas uses encrypted messages containing a one-byte operation header and the required parameters, including the administrator’s ID Token and namespace name. Depending on the operation, the message may include encryption keys, user identifiers, or permission flags.
Upon reception, the \aas verifies the ID Token using Firebase Authentication and ensures the requester has sufficient privileges. It then updates tokens via the Firebase Admin SDK when needed.
To distinguish administrators, their namespace entries are prefixed with a special marker.

Secure communication between devices and the \aas uses a combination of RSA and AES. A session key is established using RSA, after which AES is used for encrypting \gls{accm} messages. The AES key is generated by the edge server and used for a single session, while RSA keys are regenerated periodically. This ensures confidentiality and integrity of control messages exchanged with the edge.

\section{Evaluation}
\label{cha:eval}

To evaluate \sys, we adopt a twofold methodology. We first analyze whether the system achieves the security properties it is designed to provide, and  then assess the performance overhead introduced by the proposed mechanisms under realistic operational conditions, examining their impact on system efficiency and user experience.

\subsection{Security}
\label{sec:secEval}

Under the assumptions of Section~\ref{sec:models}, we evaluate the system's ability to prevent unauthorized access, data disclosure, and unauthorized publications, including attempts by revoked users to regain access to protected resources.
We hence formulate  the following questions:
\begin{inparaenum}
\item Is it possible for an external entity to read and interpret intercepted system messages?
\item Can users with unauthorized or revoked access to a namespace gain access to that namespace or its parent namespaces?
\end{inparaenum}
Although related, these scenarios represent different threat models. The first considers an external attacker with no prior access to the system, whereas the second considers a previously authorized user who may retain namespace information after revocation.

\textbf{Is it possible for an external entity to read and comprehend intercepted messages within the system?}
\label{subsec:attack}
An  attacker may attempt several strategies to access confidential content. A primary vector is interception of authentication tokens during transmission. Possession of such a token effectively allows impersonation of the user, enabling access to their namespaces, associated metadata, and encrypted content. In the case of administrative tokens, the attacker would also inherit management privileges over the corresponding namespace.

We assume that attacks against Firebase infrastructure or the mobile device itself are out of scope. The focus is strictly on interception during network communication.
User ID tokens are transmitted in three main situations:
\begin{inparaenum}
\item during initial authentication, when the token is issued by the authentication server,
\item during creation of a private namespace or modification of namespace permissions, and
\item during edge-triggered updates where credentials or permissions are synchronized with the authentication backend.
\end{inparaenum}

All communications with Firebase are protected by HTTPS over TLS, ensuring the confidentiality and integrity of authentication tokens and other exchanged data. This protection also applies to communications between edge servers and Firebase services.
The remaining attack surface is the communication between mobile devices and edge servers. To secure it, tokens are encrypted using AES, while the AES session key is exchanged through RSA encryption with the recipient's public key, ensuring that only the intended recipient can access the session material.

Another potential attack vector targets the \nsi, namely by attempting to retrieve or infer valid encryption-key versions.
A malicious user may try to discover namespace information through a brute-force attack, systematically probing randomly generated namespace IDs. This attack is mitigated by the use of 256-bit identifiers, which make exhaustive searches computationally infeasible. Furthermore, accessing the contents of a namespace also requires possession of the corresponding encryption key, which cannot be feasibly derived or enumerated.
Nevertheless, if an attacker succeeds in obtaining a valid namespace ID, it may still attempt to publish content to the namespace. While such content will be considered invalid by the \ms, they will consume system resources and generate unnecessary traffic.

A more concerning scenario arises when a malicious \ms node records valid tuples containing a namespace identifier, key version, and write tag during  write-validation procedures. Since these values correspond to valid entries in the \nsi, subsequent forged publications using the same information may be accepted by the \ms as valid. However, the attacker still lacks the namespace encryption key and therefore cannot produce meaningful content. The attack is thus limited to disrupting the system rather than compromising data confidentiality.

Although Cloth focuses primarily on privacy and access control rather than resilience against malicious participants, such behavior could be mitigated through complementary mechanisms, such as reputation-based systems~\cite{DBLP:journals/ppna/NwebonyiMC19}. Misbehavior would eventually become apparent when legitimate users are unable to decrypt newly published content, even after refreshing their keys. Such events could trigger a reputation mechanism capable of identifying and penalizing malicious nodes, thereby discouraging future attacks and improving overall system robustness.

Lastly, an attacker could theoretically intercept namespace updates or observe key version exchanges between administrators and edge services (as described in Section~\ref{subsec:revokeAccess}). Even in such cases, recovering the actual encryption key remains infeasible, as it is derived through one-way hash functions. Consequently, inversion of the key derivation process is computationally impractical. Additionally, each key rotation would require repeating this process, further increasing attack cost.

\textbf{Is it possible for users without authorization, or whose access has been revoked, to gain access to a namespace or any of its parent namespaces?}
A user who has never been granted access to a namespace is effectively in the same position as an external attacker. Such a user lacks both the namespace-specific information required to locate private namespace entries and the cryptographic material needed to decrypt their contents. Consequently, even if namespace metadata is discovered, the published data remains inaccessible without the corresponding encryption key.

A more challenging case involves a user whose access has been revoked. Unlike an external attacker, this user may retain previously acquired information, including namespace identifiers, historical key versions, or even past encryption keys. While this knowledge may simplify the identification of the target namespace, it does not enable access to newly published content.

When access is revoked, the namespace encryption key is rotated and distributed only to the remaining authorized users. As a result, any previously valid key becomes obsolete for future publications. Since the new key is never disclosed to the revoked user and cannot be feasibly derived from the old one, the user is unable to decrypt data published after the revocation event. Furthermore, updates to the \nsi ensure that only the current key version remains valid for namespace operations.

Attempts to regain access through unauthorized publications are also ineffective. Write operations require both a valid write tag and the current key version, which are verified by the \ms before content is accepted. Consequently, users with revoked permissions cannot successfully publish new content, create valid namespace updates, or re-establish access through protocol manipulation.

\subsection*{Conclusion}
Under the assumed threat model, Cloth preserves the confidentiality of data shared within private namespaces and prevents unauthorized users from accessing protected content. Intercepted communications do not reveal useful information to attackers, and revoked users are prevented from accessing newly published data through key rotation mechanisms. While malicious entities may attempt to disrupt the system by injecting invalid publications, they cannot compromise the confidentiality or integrity of legitimate data. Overall, the combination of authenticated credentials, encrypted communications, and namespace-based key management provides effective protection against unauthorized access and data disclosure in edge-based data-sharing environments.





\subsection{Performance}
\label{sec:performanceEval}

\begin{table}
    \centering
    \caption{Hardware specifications of the mobile devices}
	\label{tab:mobileDeviceSpecs}
\begin{tabular}{ l c c c  c c }
\hline
Device  & & Tablets & &  Phones\\
\midrule 
 CPU & &  \makecell{Hisilicon Kirin 960
 } && \makecell{Qualcomm SDM855 Snapdragon
}\\ 
 RAM & &  4GB && 8GB\\ 
 Storage &  & 64GB && 128 GB\\ 
 Battery & & 3200 mAh && 4100 mAh\\
 OS & & Android 9.0 + EMUI 9.1 && Android 12.0 + One UI 4.1\\
\hline
\end{tabular}
\end{table}

To assess the overhead introduced by Cloth, we compare three configurations: public namespaces (baseline), private namespaces using AES encryption, and private namespaces using the Stream Cipher variant. We evaluate three representative operations: namespace creation, content publication, and content retrieval.
%
 Experiments were conducted using Android devices and an edge server connected to the same local network. 
Hardware specifications are summarized in Table
~\ref{tab:mobileDeviceSpecs}. Unless stated otherwise, reported values correspond to the average of ten executions.

\textbf{Namespace Creation:}
Creating a private namespace requires generating cryptographic material, updating user credentials through the Access Control Service, and registering the namespace in the Namespace Repository. Public namespace creation only requires the latter step.

\begin{figure}
\centering
\scriptsize
\pgfplotstableread{
Label Total KeyGen
{Public namespace} 61 0
{Private namespace - AES} 1321 4
{Private namespace - Stream Cipher} 1770 31
}\testdata
\begin{tikzpicture}
\begin{axis}[
ybar stacked,
height = 3.5cm,
width = \linewidth,
ymin=0,
xtick=data,
legend style={
cells={anchor=west},
legend pos=north west,
},
reverse legend=true,
xticklabels from table={\testdata}{Label},
xticklabel style={text width=2.5cm,align=center},
]
\addplot
table [y=Total, meta=Label, x expr=\coordindex]
{\testdata};
\addlegendentry{Namespace Creation}
\addplot
table [y=KeyGen, meta=Label, x expr=\coordindex]
{\testdata};
\addlegendentry{Key Generation}
\end{axis}
\end{tikzpicture}
\caption{Namespace creation time and associated key generation overhead.}
\label{tab:nsCreationRes}
\vspace{10pt}
\scriptsize
    \pgfplotstableread{
        Label Total 
        {Public namespace} 69   
        {Private namespace - AES} 685
        {Private namespace - Stream Cipher} 681
    }\testdata
\begin{tikzpicture}
    \begin{axis}[
    height = 3.5cm,
    width = \linewidth,
        ybar,
        ymin=0,
        xtick=data,
        legend style={
            cells={anchor=west},
            legend pos=north west,
        },
        reverse legend=true,
        xticklabels from table={\testdata}{Label},
        xticklabel style={text width=2.5cm,align=center},
    ]
        \addplot 
            table [y=Total, meta=Label, x expr=\coordindex]
                {\testdata};

    \end{axis}
\end{tikzpicture}
    \caption{Content publishing time}
	\label{fig:publishTime}

\end{figure}

Figure~\ref{tab:nsCreationRes} presents the measured latencies. Public namespaces are created in approximately 61~ms, whereas private namespaces require between 1.3 and 1.8~seconds. Despite this difference, key generation itself contributes only marginally to the total latency. Most of the overhead results from communication with the edge services and the authentication infrastructure.
The Stream Cipher variant exhibits slightly higher latency than AES due to the generation of a larger pseudo-random key stream and the increased amount of key material exchanged during namespace creation.

\textbf{Content Publication:}
To evaluate publication overhead, we published a 16~MB file to each namespace type. Results are shown in Figure~\ref{fig:publishTime}.
Publishing to private namespaces requires content encryption and validation of the key version through the Namespace Repository. Consequently, publication latency increases from approximately 69~ms in public namespaces to around 680~ms in private namespaces.
Interestingly, both encryption variants achieve nearly identical performance. This indicates that publication costs are dominated by protocol interactions and synchronization mechanisms rather than by the encryption algorithm itself.

\textbf{Content Retrieval:}
Content retrieval is the simplest operation. After downloading the content, users only need to decrypt it using the namespace key.
For a 16~MB file, XOR-based decryption in the Stream Cipher variant completed in less than 1~ms, while AES required approximately 2~ms. In both cases, the overhead is negligible compared with communication and storage delays.

\subsection*{Conclusion}
The results show that Cloth introduces its main overhead during namespace creation and content publication, primarily due to access-control management and synchronization procedures. In contrast, the cost of encryption and decryption is small, and content retrieval performance remains essentially unaffected.

\section{Conclusion}

This paper presented \sys, a framework for enforcing access control and data privacy in device-to-device data sharing systems operating at the edge. By combining user-centric authentication, namespace-based access control, and cryptographic protection, \sys enables secure data sharing without requiring trusted storage or metadata services.

Our evaluation shows that the proposed mechanisms effectively prevent unauthorized access while preserving the low-latency characteristics expected in edge environments. Although privacy guarantees introduce additional overhead during namespace management and content publication, the impact on data access remains limited. Furthermore, the system supports dynamic permission management, including efficient user revocation through key rotation.

Overall, \sys demonstrates that strong privacy and access control can be achieved in decentralized edge data-sharing systems using lightweight mechanisms and without relying on advanced cryptographic primitives or continuous cloud interaction.

\bibliographystyle{plain} 
\bibliography{refs}

\end{document}